\documentclass[%
 reprint, 
superscriptaddress,
 amsmath,amssymb,
 aps, physrev,
floatfix,
]{revtex4-2}
\usepackage[T1]{fontenc}
\usepackage{graphicx}% Include figure files
\usepackage{dcolumn}% Align table columns on decimal point
\begin{document}

\title{\textbf{Independent control and programmable assembly of alkali and \\ alkaline-earth-like atoms in optical tweezer arrays} 
}% 

\author{Shuchang Ma}
\affiliation{%
 Advanced Materials, Hong Kong University of Science and Technology (Guangzhou), Guangzhou 511453, China 
}%

\author{Dezhou Deng}
\affiliation{%
 Advanced Materials, Hong Kong University of Science and Technology (Guangzhou), Guangzhou 511453, China 
}%

\author{Chen Chen}
\affiliation{%
 Advanced Materials, Hong Kong University of Science and Technology (Guangzhou), Guangzhou 511453, China 
}%

\author{Peng Zhu}
\affiliation{%
 Advanced Materials, Hong Kong University of Science and Technology (Guangzhou), Guangzhou 511453, China 
}%

\author{Peng Chen}%
 \email{pengchen@hkust-gz.edu.cn}
\affiliation{%
 Advanced Materials, Hong Kong University of Science and Technology (Guangzhou), Guangzhou 511453, China 
}%
\affiliation{%
 Quantum Science Center of Guangdong-Hong Kong-Macao Greater Bay Area, Shenzhen 518045, China 
}%

\date{\today}% It is always \today, today,
             %  but any date may be explicitly specified

\begin{abstract}
Combining atomic species with complementary properties in optical tweezer arrays offers new opportunities for hybrid quantum information processing, quantum simulation, and molecular assembly.
Here, we demonstrate independent control and programmable assembly of $^{87}\mathrm{Rb}$ and $^{174}\mathrm{Yb}$ atoms in a single optical tweezer system.
By exploiting species-dependent optical potentials, we achieve simultaneous species-selective loading of single atoms and controlled assembly of individual Rb--Yb pairs.
Simultaneous fluorescence imaging yields single-atom discrimination fidelities exceeding $99.9\%$ for both species.
Using independently controlled static and moving tweezers, we realize programmable coplanar and bilayer arrays and rearrange both species in parallel into prescribed mixed-species patterns.
Species-resolved measurements of Rb--Yb pairs yield an effective lifetime of 1.37(15) s and indicate that co-confinement suppresses Rb loss while enhancing Yb loss.
These results open new avenues for engineering interspecies interaction networks in programmable atom arrays and studying collisional energy exchange in the two-body limit.

\end{abstract}

\maketitle

 \begin{figure*}[t]
     \centering
     \includegraphics[width=1\linewidth]{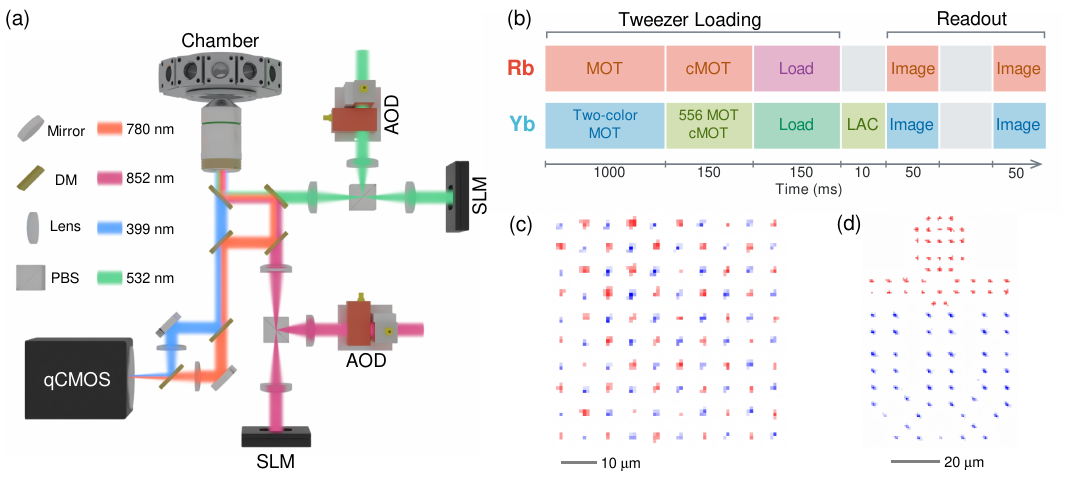}
    \caption{Dual-species optical tweezer architecture.
(a) Schematic of the experimental setup. Two spatial light modulators (SLMs) generate independently programmable static tweezer arrays at 852~nm for Rb and 532~nm
for Yb.
Two pairs of crossed acousto-optic deflectors (AODs) generate independently controlled moving tweezers for atom transport.
At each wavelength, the static and moving tweezer beams are combined using a polarizing beam splitter (PBS).
The two trapping wavelengths are combined using dichroic mirrors (DMs) and focused onto the atoms through a common objective lens with a numerical aperture of 0.5.
Fluorescence from both species is collected through the same objective, separated into independently focusable imaging channels, and projected onto separate regions of a single qCMOS camera. Several relay lenses are omitted for clarity.
(b) Simplified experimental sequence for simultaneous preparation and fluorescence detection of Rb and Yb. 
(c) Interleaved $10\times10$ array comprising 50 Rb and 50 Yb trapping sites.
(d) Programmable dual-species array forming the HKUST logo, comprising 40 Rb and 47 Yb trapping sites.
The fluorescence images in (c) and (d) are background-subtracted averages over 100 experimental runs. Red and blue indicate Rb and Yb fluorescence, respectively.
    }
     \label{fig1}
 \end{figure*}

\section{Introduction}
\label{1}

Optical tweezer arrays provide a versatile platform for quantum information processing, quantum simulation, and few-body physics through site-resolved trapping, manipulation, and detection of individual neutral atoms~\cite{weiss2017quantum,browaeys2020many}.
Recent advances have enabled large-scale coherent quantum registers~\cite{manetsch2025tweezer,chiu2025continuous}, logical quantum processors~\cite{bluvstein2024logical,bluvstein2026fault}, and programmable quantum
simulations~\cite{bernien2017probing,semeghini2021probing}.
Extending these capabilities to multiple atomic species allows us to exploit their complementary properties. In dual-species arrays, atoms of one species can store quantum information while those of the other serve as ancilla qubits for repeated readout, reducing measurement-induced disturbance of the data qubits~\cite{beterov2015rydberg,petrosyan2024fast}. 
In few-body experiments, independent preparation and control of one atom of each species allow interspecies interactions to be studied at the single-pair level.

At the array scale, the relative populations of Rb and K atoms can be controlled by adjusting their atomic densities~\cite{wei2024dual}.
Atom-by-atom rearrangement has produced mixed-isotope arrays with prescribed geometries~\cite{sheng2022defect,nakamura2024hybrid}.
In Rb--Cs arrays, species-selective manipulation has enabled continuous operation~\cite{singh2022dual}, interspecies entanglement, ancilla-assisted readout~\cite{anand2024dual}, and syndrome measurements~\cite{Miles2026}.
Multiqubit stabilizer readout has also been demonstrated in Na--Cs arrays~\cite{wang2026multiqubit}. At the single-pair level, optical tweezers have enabled precise control of collision parameters between Rydberg
atoms~\cite{hwang2025impact}, studies of state-dependent collisional loss~\cite{Xu2015,brooks2021preparation}, measurements of interspecies scattering lengths~\cite{hood2020multichannel}, and Feshbach spectroscopy~\cite{brooks2022feshbach}. 
Individual heteronuclear molecules have also been assembled from pairs of atoms~\cite{liu2018building,liu2019molecular,ruttley2023formation}.

Combining alkali and alkaline-earth-like atoms offers distinct advantages owing to their complementary electronic structures.
The different optical transition spectra of Rb and Yb give rise to markedly different wavelength dependences of their dynamic polarizabilities~\cite{safronova2006frequency,dzuba2010dynamic}.
An appropriate choice of tweezer wavelengths therefore allows the two species to be trapped selectively and manipulated independently with low interspecies crosstalk.
The Rb--Yb system is also well suited to studies of interspecies elastic collisions. Such collisions mediate interspecies thermalization and sympathetic cooling in ultracold mixtures such as Rb--Yb, Li--Yb, and Cs--Yb~\cite{Tassy2010,Ivanov2011,Guttridge2017}.
For $^{87}\mathrm{Rb}$ and $^{174}\mathrm{Yb}$, theoretical calculations predict a large positive interspecies scattering length~\cite{Borkowski2013}.
Moreover, the closed-shell electronic structure of ground-state $^{174}\mathrm{Yb}$ precludes conventional electronic spin exchange.

Recent experiments with Rb--Yb tweezer arrays have demonstrated simultaneous trapping and site-resolved imaging of $^{87}\mathrm{Rb}$ and $^{174}\mathrm{Yb}$ atoms~\cite{weber2026dual}. Continuous reloading of $^{87}\mathrm{Rb}$ and $^{171}\mathrm{Yb}$ arrays has also been demonstrated while preserving Yb nuclear-spin coherence during Rb loading and imaging~\cite{zhu2026continuously}.
To our knowledge, no prior dual-species optical tweezer system has combined independent control of two-dimensional array geometries, parallel rearrangement of both species, and on-demand assembly of selected atoms into heteronuclear pairs. Combining these capabilities extends spatial control from programmable array geometries to controlled contact between selected atoms.
Control over site occupations and interatomic separations offers a way to tailor networks of interspecies interactions across an array. 
Co-confinement of selected atoms provides a controlled setting for studying interspecies collisions and energy exchange in the two-body limit.
Integrating these operations within a single system requires precise three-dimensional registration of the two arrays. 
This is particularly challenging because the wavelengths used for trapping and imaging through a common objective span hundreds of nanometers.

Here, we demonstrate independent control and programmable assembly of $^{87}\mathrm{Rb}$ and $^{174}\mathrm{Yb}$ atoms from the array scale to the single-pair level.
Our approach exploits the different optical responses of the two species at 532 and 852~nm to combine species-selective manipulation with co-confinement.
We simultaneously load both species into their respective tweezer arrays and subsequently image them together with single-atom resolution.
Independent control of static tweezers enables programmable coplanar and bilayer configurations with tunable relative transverse displacements, orientations, and axial separations.
Using independently driven moving tweezers, we rearrange Rb and Yb atoms in parallel to form prescribed mixed-species patterns. 
The attractive potential experienced by both species at 852~nm also allows us to assemble individual Rb--Yb pairs in a common tweezer.
Species-resolved measurements yield an effective pair lifetime of 1.37(15)~s. The fitted loss rates shift in opposite directions upon co-confinement, decreasing for Rb and increasing for Yb relative to the corresponding single-atom controls.

\section{Architecture for independent dual-species control}
\label{2}

To control the array geometry and site occupations independently for each species, we combine a static tweezer array with a moving tweezer at each wavelength, 532~nm and 852~nm [Fig.~\ref{fig1}(a)]. Using transition data for Rb~\cite{herold2012precision} and an empirical polarizability model for Yb~\cite{hohn2023state}, we estimate the ground-state scalar polarizabilities of Rb and Yb at 532~nm to be $-249$ and $258$~a.u., respectively.
The 532~nm tweezers thus attract Yb and repel Rb. At 852~nm, the corresponding polarizabilities are approximately $2080$ and $176$~a.u.
Both species experience attractive potentials, with a trap depth for Rb approximately 11.8 times that for Yb.
This choice of wavelengths enables species-selective manipulation and controlled co-confinement without requiring an additional trapping wavelength.

Two spatial light modulators (SLMs) generate the programmable static tweezer arrays, allowing us to independently control the transverse geometry and axial position of each species.
Two pairs of crossed acousto-optic deflectors (AODs) generate the moving tweezers for single-atom transport, with trajectories and timing programmed separately for each species.
At each wavelength, the static and moving tweezer beams are combined using a polarizing beam splitter (PBS).
Dichroic mirrors then combine the two wavelengths, and a common objective lens  with a numerical aperture of 0.5 focuses the beams onto the atoms.
For the trap-depth calculations, we use nominal tweezer waists of $1.04~\mu\mathrm{m}$ at 852~nm and $0.65~\mu\mathrm{m}$ at 532~nm.

Fluorescence from Rb at 780~nm and Yb at 399~nm is collected through the same objective lens and separated into two independent imaging channels using dichroic mirrors.
Each imaging channel can be focused independently on its corresponding atomic plane.
The two fluorescence signals are projected onto separate regions of a single qCMOS camera, enabling simultaneous, species-resolved imaging of both coplanar and axially separated arrays.

Fig.~\ref{fig1}(b) illustrates a simplified experimental sequence for the simultaneous preparation and detection of Rb and Yb atoms.
The Rb and Yb magneto-optical traps (MOTs) operate in parallel during capture and cooling. After compression, we load the two tweezer arrays simultaneously.
Each camera exposure records fluorescence from both species. Parallel preparation of both species eliminates the additional hold time associated with sequential loading.
Details of the preparation and imaging procedures are provided in Appendixes~\ref{app.A} and \ref{app.B}.

Figs.~\ref{fig1}(c) and~\ref{fig1}(d) illustrate the spatial programmability of the dual-species arrays.
By independently controlling the holograms displayed on the two SLMs, we can assign trapping sites of each species to prescribed positions within a common field of view.
Fig.~\ref{fig1}(c) shows an interleaved $10\times10$ array comprising 50 Rb and 50 Yb trapping sites, with a nearest-neighbor spacing of approximately $6.5~\mu\mathrm{m}$.
Fig.~\ref{fig1}(d) shows a more complex configuration forming the HKUST logo, comprising 40 Rb and 47 Yb trapping sites.
Both configurations are generated without modifying the optical setup.

\section{Species-selective loading and simultaneous readout}
\label{3}

The 852~nm tweezers intended for Rb also attract Yb. To quantify their selectivity, we compare Yb loading into these tweezers with and without Rb present.
We also test whether simultaneous loading affects the loading probability of either species in its designated array.
In both measurements, we infer site occupations from the first fluorescence image after preparation [Fig.~\ref{fig1}(b)].

\begin{figure}[t]
    \centering
    \includegraphics[width=\columnwidth]{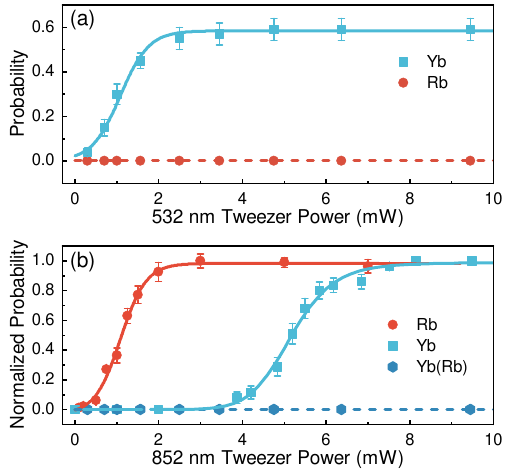}
    \caption{
    Species-selective loading of Rb and Yb.
    (a) Loading probabilities of Rb (red circles) and Yb (blue squares)
    as a function of the $532$~nm tweezer power per site.
    (b) Normalized loading probabilities as a function of the $852$~nm
    tweezer power per site. Red circles and blue squares represent the
    loading probabilities for Rb and Yb under single-species loading
    conditions, respectively. Dark blue hexagons represent the Yb loading
    probability in the presence of Rb during simultaneous loading.
    The loading probabilities are normalized to the respective saturation
    values under single-species loading conditions.
    }
    \label{fig2}
\end{figure}

In the 532~nm tweezers, the Yb loading probability approaches saturation at approximately 2.0~mW per site ($U/k_{\mathrm{B}}=175~\mu\mathrm{K}$), while no Rb occupation
is detected over the investigated power range [Fig.~\ref{fig2}(a)].
Fig.~\ref{fig2}(b) shows the loading probabilities in the 852~nm tweezers, normalized to the respective saturation values under single-species loading conditions.
When loaded separately, Rb and Yb reach near-saturation loading probabilities at approximately 1.9~mW per site ($U_{\mathrm{Rb}}/k_{\mathrm{B}}=520~\mu\mathrm{K}$) and
6.6~mW per site ($U_{\mathrm{Yb}}/k_{\mathrm{B}}=150~\mu\mathrm{K}$), respectively.
Under simultaneous loading conditions, however, we detect no Yb occupation in the 852~nm tweezers, even at powers for which the Yb loading probability has saturated in the absence of Rb.
The presence of Rb thus suppresses Yb final occupation in the 852~nm tweezers, enhancing their effective selectivity for Rb beyond that provided by the trap-depth difference alone.

For subsequent array preparation experiments, we operate the 852~nm tweezers at 5~mW per site ($U_{\mathrm{Rb}}/k_{\mathrm{B}}=1.4~\mathrm{mK}$) and the 532~nm tweezers at 25~mW per site ($U_{\mathrm{Yb}}/k_{\mathrm{B}}=2.2~\mathrm{mK}$).
At these operating powers, the Rb loading probability in the 852~nm array is 55.0(52)\% under single-species loading and 55.3(50)\% under simultaneous loading.
The corresponding Yb loading probabilities in the 532~nm array are 59.6(47)\% and 60.0(22)\%, respectively.
Within experimental uncertainties, simultaneous loading preserves the loading probability of each species in its designated array while suppressing unwanted Yb occupation in the 852~nm tweezers.

 \begin{figure*}[t]
     \centering
     \includegraphics[width=1\linewidth]{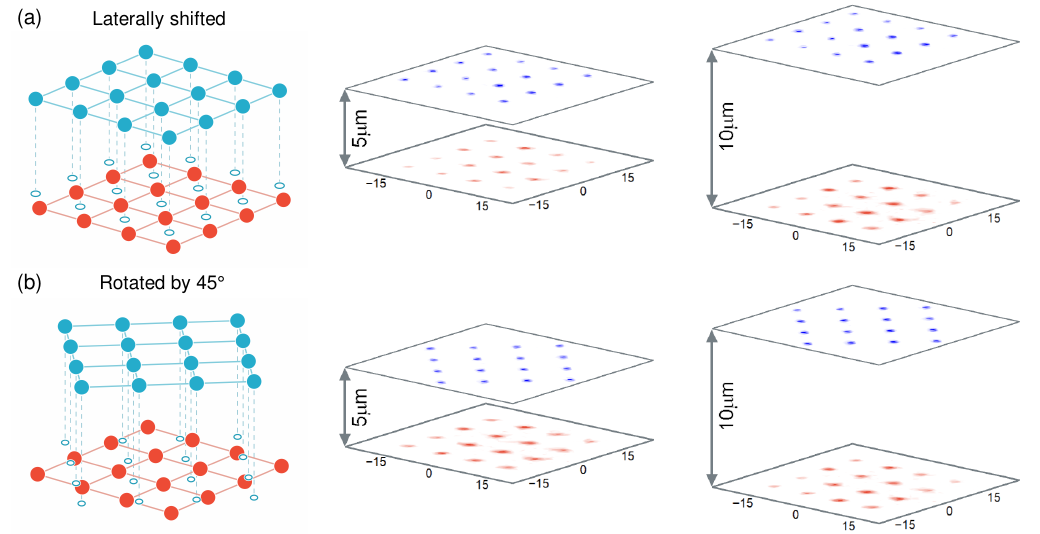}
    \caption{Programmable dual-species bilayer arrays. Each layer consists of a
$4\times4$ tweezer array with an in-plane lattice spacing of $10~\mu$m.
(a) Laterally shifted configuration, in which the Yb array is displaced by $5~\mu$m along both transverse axes relative to the Rb array.
(b) Rotated configuration,  in which the Yb array is rotated by $45^\circ$ relative to the Rb array about their common central axis. 
The left panels show three-dimensional schematics of the two configurations. Filled red and blue circles denote Rb and Yb sites, respectively. Dashed lines indicate the projections of the Yb sites onto the Rb plane, marked by open blue circles.
The middle and right panels show three-dimensional representations of simultaneously acquired fluorescence images of the two layers at axial separations of $\Delta z=5~\mu\mathrm{m}$ and $10~\mu\mathrm{m}$, respectively.
All fluorescence images are background-subtracted averages over $100$ experimental runs.
}
     \label{fig3}
     \end{figure*}

The suppression of Yb occupation in the presence of Rb suggests that interspecies processes contribute to the loading dynamics.
One possible explanation involves interspecies light-assisted collisions, which can lead to atom loss in ultracold Rb--Yb mixtures~\cite{nemitz2009production,Vaidya2015RbYb}.
Following the loss of both atoms in such a collision, Rb may be preferentially reloaded from the surrounding
MOT, similar to the mechanism proposed for Rb--Cs
tweezers~\cite{brooks2021preparation}.
This process could suppress the final Yb occupation while masking collision-induced Rb loss in the measured loading probabilities.

\begin{figure*}[t]
     \centering
     \includegraphics[width=1\linewidth]{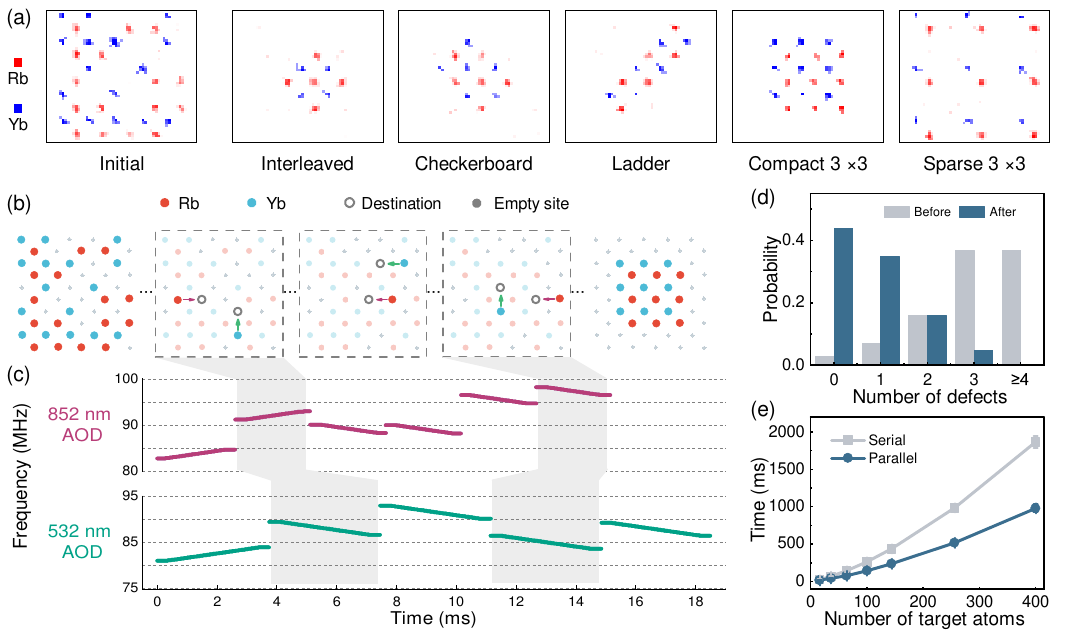}
    \caption{Parallel rearrangement of Rb and Yb atoms. 
    (a) Representative fluorescence images of an initial atomic configuration and five target patterns prepared by parallel rearrangement in separate experimental runs. Red and blue represent Rb and Yb fluorescence, respectively.
    (b) Schematic of selected transport steps during the simultaneous rearrangement of two interleaved $3\times3$ arrays of Rb and Yb atoms. Filled red and blue circles denote Rb and Yb atoms, respectively. Gray dots indicate empty trapping sites and open circles mark the destinations of the transported atoms. Purple and green arrows indicate the transport directions of Rb and Yb atoms, respectively.
    (c) Time-dependent drive frequencies of the AODs controlling the $852$~nm (purple) and $532$~nm (green) moving tweezers. Shaded regions indicate the frequency sweeps corresponding to the transport steps illustrated in (b).
    (d) Probability distributions of the number of defects before (gray) and after (blue) parallel rearrangement for the nine-site interleaved pattern shown in (a), comprising five Rb sites and four Yb sites. The distributions are obtained from 100 experimental runs.
    (e) Simulated mean rearrangement times for serial (gray squares) and parallel (blue circles) rearrangement as a function of the total number of target atoms $N$.
    Both schemes use identical transport sequences for each successfully planned initial configuration.
    }
     \label{fig4}
     \end{figure*}
     
Following simultaneous loading, we detect both species by fluorescence imaging with an exposure time of 50~ms per image.
From double-Gaussian fits to the count distributions [Appendix~\ref{app.B}], we obtain single-atom discrimination fidelities of 99.995(2)\% for Rb and 99.936(16)\% for Yb.
From two consecutive fluorescence images, we determine the probability that a site occupied in the first image remains occupied in the second, obtaining imaging survival probabilities of 95.7(27)\% for Rb and 91.6(25)\% for Yb.

\begin{figure*}[t]
     \centering
     \includegraphics[width=1\linewidth]{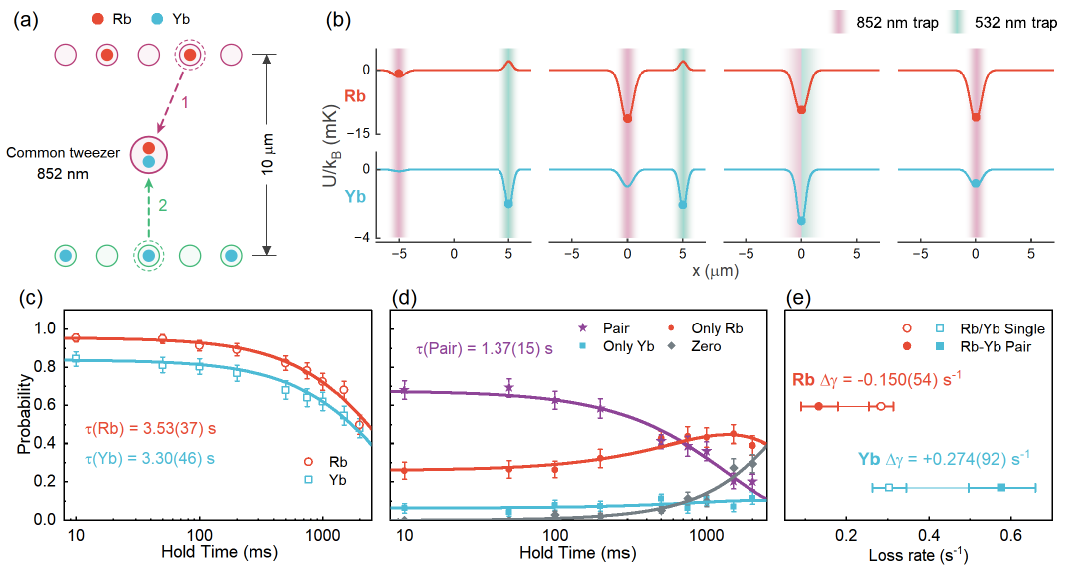}
    \caption{Controlled assembly and loss dynamics of individual Rb--Yb atom pairs. 
    (a) Schematic of the atom-pair assembly protocol. One Rb atom and one Yb atom are selected from two separate $1\times5$ reservoir arrays separated by $10~\mu$m and sequentially transported to a common $852$ nm tweezer. Numbered arrows indicate the order of the transfers. 
    (b) Optical potentials experienced by Rb (top) and Yb (bottom) at four stages of the assembly sequence. From left to right, the atoms are initially confined in separate tweezers, the Rb atom is transferred to the common $852$ nm tweezer, the $532$ nm tweezer carrying the Yb atom is brought into overlap with the common tweezer, and the $532$ nm tweezer is switched off. Colored dots indicate the atomic positions.
   (c) Single-atom recovery probabilities versus hold time in the common 852~nm tweezer. Both moving tweezers follow the same trajectories, power profiles, and timing as in pair assembly, with the tweezer for the other species left empty.
    (d) Probabilities of recovering both atoms (Pair), only Rb (Only Rb), only Yb (Only Yb), or neither atom (Zero) after pair assembly.
    In (c) and (d), error bars denote standard errors of the measured probabilities. The solid curves in (c) and (d) and the rates in (e) are obtained from a joint maximum-likelihood fit to both data sets using model A (Appendix~\ref{app.D}). (e) Single-atom reference loss rates (open symbols) and individual loss rates during co-confinement (filled symbols) for Rb (circles) and Yb (squares). The labels give the corresponding rate shifts $\Delta\gamma_s$.
    }
     \label{fig5}
     \end{figure*}

\section{Independent spatial control of dual-species arrays}
\label{4}

Having established simultaneous species-selective loading and single-atom detection, we turn to independent control of Rb and Yb.
The ability to vary the relative geometry of the two arrays provides an additional degree of freedom for engineering interspecies interactions, tailoring qubit connectivity,
and exploring complex quantum many-body systems~\cite{ireland2024interspecies,bluvstein2022quantum,cesa2026engineering}.
The static tweezers define the spatial arrangement of the trapping sites, while moving tweezers redistribute individual atoms among these sites.

\subsection{Programmable bilayer arrays}
We prepare dual-species bilayer arrays by placing the 852 and 532~nm tweezer arrays in separate focal planes.
By programming the two SLMs independently, we can translate or rotate the Yb array relative to the Rb array at a fixed axial separation $\Delta z$. We can also vary $\Delta z$ continuously while preserving the in-plane geometry of both arrays.
 
We detect Rb and Yb fluorescence at 780 and 399~nm, respectively, through separate imaging channels. To establish a common transverse coordinate system, we use a single 852~nm tweezer as a spatial reference for both species.
An affine transformation between the two imaging channels yields a root-mean-square residual of $0.24~\mu\mathrm{m}$ across nine reference positions.
We determine the axial overlap of the two arrays using round-trip transfer of single Yb atoms between the 532 and 852~nm tweezers.
The position of maximum round-trip transfer probability defines $\Delta z=0$.
We calibrate the axial displacement of the tweezer array as a function of the Fresnel lens phase applied to the SLM.
Details of the spatial registration and axial calibration are provided in Appendix~\ref{app.C}.

Fig.~\ref{fig3} shows simultaneously acquired fluorescence images of two representative bilayer configurations at axial separations of $\Delta z=5$ and $10~\mu\mathrm{m}$.
Each layer consists of a $4\times4$ square array with an in-plane lattice spacing of $10~\mu\mathrm{m}$.
In Fig.~\ref{fig3}(a), the Yb array is displaced relative to the Rb array by half a lattice spacing ($5~\mu\mathrm{m}$)
along each transverse axis.
In Fig.~\ref{fig3}(b), the centers of the two arrays are aligned along the optical axis, and the Yb array is rotated by $45^\circ$ relative to the Rb array.

\subsection{Parallel rearrangement of Rb and Yb atoms}
For a fixed trapping geometry, stochastic loading leads to shot-to-shot variations in site occupation.
To prepare prescribed distributions of Rb and Yb atoms in individual experimental runs, we rearrange both species in parallel using independently controlled moving tweezers.
For these experiments, we use interleaved tweezer arrays in a common focal plane.
Fig.~\ref{fig4}(a) shows a representative initial atomic configuration and five target patterns assembled in separate experimental runs.
From the initial fluorescence images, we identify occupied sites and independently plan transport sequences for each species to fill its vacant target sites.

The 532~nm moving tweezer repels Rb, whereas the 852~nm moving tweezer weakly attracts Yb.
To limit perturbations of atoms of the other species, we transport atoms along the rows and columns of their respective arrays.
In this interleaved geometry, the transport paths pass between the static trapping sites of the other species.
Fig.~\ref{fig4}(b) illustrates selected transport steps during the assembly of two interleaved $3\times3$ arrays of Rb and Yb atoms.
The corresponding time-dependent AOD drive frequencies are shown in Fig.~\ref{fig4}(c).
The frequency sweeps for the two species overlap in time, even when individual moves differ in direction, distance, and duration.
The two transport sequences thus proceed independently and in parallel, without requiring individual moves to start or end simultaneously.
Excess atoms are removed at the end of the rearrangement sequence.

To test for interspecies crosstalk during transport, we rearrange one species and measure the survival of the other.
Relative to control runs without rearrangement, the survival probability of stationary Rb changes by $+0.39(94)$ percentage points  when we rearrange Yb, and that of stationary Yb changes by $0.0(16)$ percentage points when we rearrange Rb.
We resolve no additional loss of either stationary species under these conditions.

Fig.~\ref{fig4}(d) shows the distributions of the number of defects before and after parallel rearrangement over 100 experimental runs for the nine-site interleaved pattern
in Fig.~\ref{fig4}(a), comprising five Rb sites and four Yb sites.
A defect is defined as a target site lacking an atom of the designated species.
After rearrangement, the mean filling fraction reaches $90.9(10)\%$, with a defect-free preparation probability of $44(5)\%$. 
Assuming complete assignment of atoms to target sites and lossless rearrangement, the imaging survival probabilities measured in Sec.~\ref{3} yield an expected mean filling fraction of $93.9\%$.
This estimate suggests that imaging-related loss accounts for a substantial fraction of the observed defects. Higher imaging survival probabilities reported for both species~\cite{wei2026enhanced,muzifalconi2025microsecond} suggest that further optimization of imaging and cooling could improve assembly performance.

Numerical simulations extend our comparison of serial and parallel rearrangement to arrays containing up to 400 target atoms.
Fig.~\ref{fig4}(e) compares the mean transport times for the two schemes as a function of the total number of target atoms $N$.
For each $N$, we use identical transport sequences for both schemes and average only over initial configurations for which planning succeeds for both species.
Neglecting synchronization overhead, the serial transport time is the sum of the two sequence durations, whereas the parallel transport time is the longer of the two.
The relative reduction in mean transport time increases from $41.5\%$ at $N=16$ to $47.7\%$ at $N=400$, approaching the theoretical upper limit of $50\%$.
Details of the rearrangement algorithm and numerical simulations are provided in Appendix~\ref{app.F}.

\section{Controlled assembly and loss dynamics of individual Rb--Yb pairs}
\label{6}
The same optical potentials that enable independent transport of Rb and Yb also allow us to assemble individual Rb--Yb pairs.
Although the presence of Rb suppresses Yb occupation of the 852~nm tweezers during simultaneous loading [Fig.~\ref{fig2}(b)], these tweezers attract both species and can confine them together after loading.

Fig.~\ref{fig5}(a) illustrates the atom-pair assembly protocol.
We load Rb and Yb into separate $1\times5$ reservoir arrays spaced $10~\mu\mathrm{m}$ apart.
In $97.83(49)\%$ of experimental runs, the initial fluorescence image shows at least one atom of the designated species in each reservoir.
In these runs, we select one atom from each reservoir and use independently controlled moving tweezers to transport them sequentially to the common trap.

Fig.~\ref{fig5}(b) shows the optical potentials for both species at successive stages of assembly.
We first transfer the selected Rb atom to the common 852~nm tweezer.
We then overlap the 532~nm tweezer carrying Yb with the common tweezer and switch off the 532~nm light, leaving both atoms in the 852~nm tweezer.
The trap depths in the common tweezer are approximately $11.8~\mathrm{mK}$ for Rb and $1.0~\mathrm{mK}$ for Yb.
After a variable hold time $t$, we reverse the transport sequence and record a fluorescence image of the original sites.
The four possible outcomes are recovery of both atoms (Pair), only Rb (Only Rb), only Yb (Only Yb), or neither atom (Zero).

For the single-atom experiments, we repeat the full assembly, hold, and recovery sequence with only Rb or only Yb present.
We keep the trajectories, powers, and timing of both moving tweezers identical to those in the pair measurements, leaving the tweezer for the absent species empty.
Fig.~\ref{fig5}(c) shows the resulting single-atom recovery probabilities as a function of the hold time in the common 852~nm tweezer.
Following pair assembly, the probability of recovering both atoms decreases with increasing hold time, while that of recovering only Rb initially increases [Fig.~\ref{fig5}(d)]. In contrast, the probability of recovering only Yb remains low throughout the measured time range. Because this asymmetry is already present at $10~\mathrm{ms}$, we allow the initial probabilities of the four outcomes to vary subject to normalization and nonnegativity.

We jointly fit the single-atom and pair recovery data in Figs.~\ref{fig5}(c) and~\ref{fig5}(d) using a four-state rate model for the pair measurements (Appendix~\ref{app.D}).
For a trapped pair, $\gamma_s^{\mathrm{pair}}$ denotes the rate of losing only the atom of species $s\in\{\mathrm{Rb},\mathrm{Yb}\}$, and $\gamma_2$ denotes the rate of losing both atoms in a single event. 
In the reference model, once one atom is lost, the remaining atom of species $s$ has the same loss rate $\gamma_s^{\mathrm{single}}$ as in the single-atom experiment.

The joint fit yields an effective pair lifetime of $\tau_{\mathrm{pair}}=1.37(15)~\mathrm{s}$, compared with $\tau_{\mathrm{ind}}=1.71(15)~\mathrm{s}$ expected for independent loss at the fitted single-atom reference rates.
The species-resolved loss rates reveal opposite effects of co-confinement on Rb and Yb [Fig.~\ref{fig5}(e)]. In the reference model, the Rb loss rate decreases from $0.283(29)$ to $0.133(45)~\mathrm{s}^{-1}$, whereas
the Yb loss rate increases from $0.303(41)$ to $0.577(81)~\mathrm{s}^{-1}$.
Defining $\Delta\gamma_s=\gamma_s^{\mathrm{pair}}
-\gamma_s^{\mathrm{single}}$, we obtain
$\Delta\gamma_{\mathrm{Rb}}=-0.150(54)~\mathrm{s}^{-1}$ and $\Delta\gamma_{\mathrm{Yb}}=+0.274(92)~\mathrm{s}^{-1}$.

Notably, the second-scale lifetime of Rb--Yb pairs
substantially exceeds the characteristic loss times
reported for Rb--Cs and Na--Cs pairs with both atoms
prepared in their respective lower hyperfine
manifolds~\cite{brooks2021preparation,liu2018building}.
The same studies also investigated pairs prepared in
mixtures of hyperfine states, for which decay was
dominated by hyperfine-changing collisions that
ejected both atoms.
In contrast, Rb--Yb pairs exhibit a pronounced
asymmetry in their species-resolved loss dynamics.
The dominant fitted decay channel is the loss of Yb
alone, leaving Rb in the common tweezer.
This accounts for the initial increase in the
probability of recovering only Rb in Fig.~\ref{fig5}(d).
The fitted rate for direct two-atom loss, $\gamma_2$,
is consistent with zero.

Despite the substantial difference in trap depths, Rb and Yb exhibit similar single-atom loss rates [Fig.~\ref{fig5}(e)].
Assuming that background losses remain unchanged and that the remaining Rb losses arise from heating-induced escape, the reduced Rb loss rate
during co-confinement suggests a suppression of such escape.
Elastic interspecies collisions provide a possible mechanism for the opposite shifts in the individual loss rates.
When the total motional energy of the pair lies between the two trap depths, energy transfer from Rb to Yb can lead to the escape of Yb while reducing
the motional energy of Rb.

\section{Conclusion and outlook}
Using only two trapping wavelengths, we independently control $^{87}\mathrm{Rb}$ and $^{174}\mathrm{Yb}$ tweezer arrays and assemble individual Rb--Yb pairs.
We load Rb and Yb simultaneously into the 852 and 532~nm tweezer arrays, respectively, and resolve individual atoms of both species in common camera exposure.
We tune the relative in-plane displacement and orientation of the two arrays independently of their axial separation.
In coplanar arrays, we rearrange both species in parallel into prescribed mixed-species patterns.

During loading, the presence of Rb suppresses Yb occupation of the 852~nm tweezers, enhancing their selectivity for Rb.
After loading, we exploit the attractive potential at 852~nm for both species to transfer a selected Yb atom into a tweezer already holding a single Rb atom.
We measure an effective pair lifetime of $1.37(15)~\mathrm{s}$.
The fitted loss rates during co-confinement are lower for Rb and higher for Yb than in the corresponding single-atom controls.

Combining parallel rearrangement with independent control of the two array geometries would allow us to tailor Rydberg interaction networks in both coplanar and bilayer configurations.
For example, translating one array relative to the other would tune interspecies Rydberg interactions without changing the distances between atoms of the same species.
With $^{171}\mathrm{Yb}$ in place of $^{174}\mathrm{Yb}$, we could
combine Yb nuclear-spin qubits~\cite{ma2022universal,jenkins2022ytterbium} with Rydberg-mediated gates between Rb qubits~\cite{levine2019parallel,evered2023high}. Interspecies Rydberg interactions could further enable ancilla-assisted multiqubit
readout~\cite{zhang2025dualtype}.

For individual Rb--Yb pairs, controlling the initial motional energies of the two atoms would enable systematic studies of interspecies energy exchange in the two-body limit.
Such measurements would help clarify the role of elastic collisions in the observed preferential loss of Yb.
Repeatedly pairing the same Rb atom with freshly cooled Yb atoms could provide a route to sympathetic cooling at the single-atom level.
Preparing both atoms in well-defined internal and motional states would also facilitate the assembly of ultracold RbYb molecules, which possess a permanent electric dipole moment and an unpaired electron in their electronic ground state~\cite{sorensen2009four,Brue2013}.

\begin{acknowledgments}
We acknowledge Prof.~Bo Yan, Prof.~Dajun Wang, and Dr.~Entong Zhao for helpful discussion.  
This research was supported by the Guangdong-Hong Kong-Macau Greater Bay Area Quantum Science Center and funded through the Guangdong Province Quantum Science Strategic Initiative (Grant No.~GDZX2302005), Guangdong University Featured Innovation Program Project (2024KTSCX036), Guangzhou-HKUST(GZ) Joint Funding Program (No.~2025A03J3783), and Guangzhou Municipal Science and Technology Project (No.~2025A04J7077, No.~2025A03J3861, No.~2024A04J4351).
\end{acknowledgments}

\appendix

\section{Dual-species preparation and experimental sequence}
\label{app.A}

\subsection{2D MOTs and Zeeman slower} 
Atomic beams emitted from the Rb and Yb ovens are captured and cooled in their respective 2D MOTs, which serve as sources of cold atoms for the subsequent 3D MOTs.
For Rb, the MOT cooling light is detuned by $-31.8$ MHz ($-5.2\,\Gamma_{\rm Rb}$) from the cycling transition
$5\,^{2}\mathrm{S}_{1/2}, F=2 \rightarrow 5\,^{2}\mathrm{P}_{3/2}, F'=3$,
with a total power of $80$~mW ($s=I/I_{sat} \approx 15.8$).
Repump light is resonant with the
$5\,^{2}\mathrm{S}_{1/2}, F=1 \rightarrow 5\,^{2}\mathrm{P}_{3/2}, F'=2$
transition to maintain the cooling cycle. 
For Yb, the $2$D  MOT operates on the broad
$6\mathrm{s}^{2}\,^{1}\mathrm{S}_{0} \rightarrow 6\mathrm{s}6\mathrm{p}\,^{1}\mathrm{P}_{1}$
transition at $399$~nm. The cooling light has a total power of $80$~mW ($s \approx 0.67$) and a detuning of $-34$~MHz ($-1.2\,\Gamma_{399}$).

For each species, a dual-beam Zeeman-slower scheme is employed to enhance the loading of the $2$D MOT \cite{chen2025compact}. The Zeeman-slower light has a power of $80$ mW and a detuning of $-140$ MHz for Rb, and a power of $100$ mW and a detuning of $-340$ MHz for Yb.
A common set of permanent magnets generates both the transverse quadrupole field for the $2$D MOT and the spatially varying magnetic field required for Zeeman slowing.
Resonant push beams at $780$ nm (Rb) and $399$ nm (Yb) then propel the cold atoms through the differential-pumping tube into the science chamber.

 \begin{figure}[t]
     \centering
    \includegraphics[width=1\linewidth]{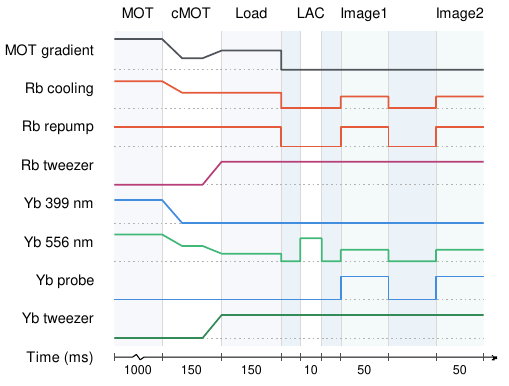}
    \caption{Experimental sequence for simultaneous preparation and imaging of Rb and Yb atoms.
    Both species are simultaneously loaded into their respective magneto-optical traps (MOTs) for $1$ s, followed by a $150$ ms compressed MOT (cMOT) stage. The two optical tweezer arrays are then loaded simultaneously for $150$ ms. After the MOT beams and magnetic-field gradient are switched off, a $10$ ms pulse of $556$ nm light induces light-assisted collisions (LACs) in the Yb tweezers. Two fluorescence images are acquired before and after the experimental operations, with both species detected simultaneously during each 50~ms exposure.
    }
     \label{A}
 \end{figure}

\subsection{3D MOTs} 

Rb and Yb atoms are simultaneously loaded into their respective three-dimensional magneto-optical traps ($3$D MOTs). The experimental sequence is shown in Fig. \ref{A}.
During MOT loading, the magnetic-field gradient is set to $40$ G/cm.
For Rb, the $3$D MOT employs the same cooling and repumping transitions as the $2$D MOT. The total cooling light has a power of $36$~mW ($s \approx 28$) and a detuning of $-11.8$~MHz ($-1.9\,\Gamma_{\rm Rb}$).
For Yb, a two-color MOT is employed to enhance the capture efficiency.
 The four horizontal beams contain both the $399$~nm light and the $556$~nm light ($6\mathrm{s}^{2}\,^{1}\mathrm{S}_{0} \rightarrow 6\mathrm{s}6\mathrm{p}\,^{3}\mathrm{P}_{1}$), whereas the two vertical beams contain only the $556$~nm light. 
The $399$~nm light has a total power of $40$~mW ($s \approx 0.86$) and a detuning of $-34$~MHz ($-1.2\,\Gamma_{399}$).
The $556$~nm light has a total power of $150$~mW ($s \approx 1.4\times10^{3}$) and a detuning of $-1.5$~MHz ($-8.2\,\Gamma_{556}$).

After $1$ s of loading, the magnetic field gradient is reduced to $6$ G/cm over $50$ ms.
The total power of $780$ nm cooling light is reduced to $1.2$ mW ($s \approx 0.95$) and the detuning is changed to $-15.8$ MHz ($-2.6\,\Gamma_{\rm Rb}$). Meanwhile, the 399 nm light is switched off and the total power of the 556 nm light is reduced to $2.6$ mW ($s\approx24$) and the detuning is changed to $-0.7$ MHz ($-3.8\,\Gamma_{556}$). The two-color Yb MOT thus transitions into a narrow-line MOT.

 To further increase the atomic cloud density and lower the temperature, we apply a simultaneous compressed MOT stage for both species. 
 During this stage, the magnetic field gradient is increased to $12$ G/cm.
The Rb cooling light parameters remain unchanged.
For Yb, the 556 nm cooling light power is reduced to $80~\mu$W ($s \approx 0.73$).
At the end of the cooling sequence, we obtain approximately 
$4\times10^5$  Rb atoms and $2\times10^6$  Yb atoms with corresponding number densities of $2.7\times10^{10}\mathrm{cm}^{-3}$ and $4\times10^{11}\,\mathrm{cm}^{-3}$, respectively.
Time-of-flight absorption imaging yields cloud temperatures of $T_{\mathrm{Rb}}=25~\mu\mathrm{K}$
and $T_{\mathrm{Yb}}=12~\mu\mathrm{K}$.

\subsection{Tweezer loading and single-atom preparation} 

Following the compression stage, the $852$ nm and $532$ nm
optical tweezer arrays are overlapped with the respective
cMOTs for $150$ ms to simultaneously load Rb and Yb atoms.
During this stage, both tweezer arrays are operated at
their respective loading powers of $5$ mW and $25$ mW per
site.

After loading, the MOT magnetic-field gradient and cooling
beams are switched off, while both optical tweezer arrays
remain on. During the subsequent $10$ ms interval, untrapped
Rb atoms leave the imaging region. Simultaneously, a
$10$ ms pulse of $556$ nm light is applied to Yb to induce
light-assisted collisions in multiply occupied tweezers,
resulting in pairwise atom loss and leaving either zero
or one atom per tweezer.
For Rb, light-assisted collisions occur during the
subsequent fluorescence imaging stage~\cite{brown2019gray}.

We then simultaneously image both species with an
exposure time of $50$ ms. The first image determines the
initial site occupations of the two species. A second
image is acquired after the intervening experimental
sequence to determine the final site occupations.
Both images are recorded using the same imaging
conditions. The complete experimental sequence is
illustrated in Fig.~\ref{A}, and details of the
simultaneous fluorescence imaging and occupancy
discrimination are provided in Appendix~\ref{app.B}.

\section{Simultaneous dual-species fluorescence imaging}
\label{app.B}

\subsection{Fluorescence excitation and detection} 

Rb and Yb atoms are imaged simultaneously with an exposure time of 50~ms per image.
For Rb, four horizontal cooling beams at $780~\mathrm{nm}$,
together with a repump beam, provide fluorescence
excitation and polarization-gradient cooling.
Each cooling beam has a power of $12.5~\mathrm{mW}$
and an effective detuning of $-78.8~\mathrm{MHz}$. The repump beam has a power of $2.3~\mathrm{mW}$. All five beams have a $1/e^2$ diameter of $10~\mathrm{mm}$.
For Yb, fluorescence is excited on the broad
$^{1}S_{0}\rightarrow{}^{1}P_{1}$ transition using
a single $399~\mathrm{nm}$ beam with a power of
$30~\mu\mathrm{W}$ and a $1/e^2$ diameter of
$4~\mathrm{mm}$. Simultaneous laser cooling on the
narrow $^{1}S_{0}\rightarrow{}^{3}P_{1}$ transition
at $556~\mathrm{nm}$ counteracts recoil heating
induced by photon scattering~\cite{yamamoto2016ytterbium}.

Fluorescence from both species is collected through the same objective lens and separated into two imaging channels using dichroic mirrors. The two channels are independently focused onto their respective atomic planes and projected onto separate regions of a single qCMOS camera  (ORCA-Quest C15550-20UP, Hamamatsu Photonics). This configuration enables simultaneous species-resolved imaging of both coplanar and axially separated arrays.

Both imaging channels have a magnification of $10\times$. The camera has a physical pixel size of
$4.6~\mu\mathrm{m}$ and is operated in $2\times2$ binning mode, corresponding to an effective pixel size of $0.92~\mu\mathrm{m}$ in the atomic plane.
For each trapping site, the fluorescence signal is obtained by integrating the camera counts over a $3\times3$ pixel region of interest (ROI), corresponding to an area of $2.76\times2.76~\mu\mathrm{m}^{2}$ in the atomic plane.

\subsection{Single-atom discrimination fidelity} 
\begin{figure}[t]
    \centering
    \includegraphics[width=\columnwidth]{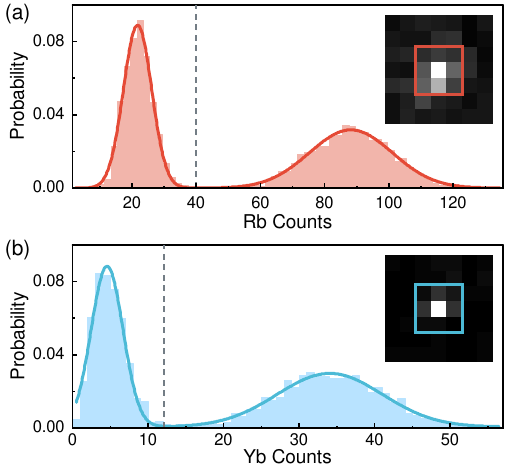}
    \caption{Histograms of integrated fluorescence counts for Rb and Yb, respectively, acquired from simultaneous imaging with an exposure time of 50~ms. Solid curves are double-Gaussian fits, and the vertical dashed lines indicate the optimal discrimination threshold. Insets show representative single-atom fluorescence images, with colored boxes indicating the $3\times3$-pixel regions of interest used for fluorescence integration.
    }
    \label{B}
\end{figure}

To quantify the single-atom discrimination fidelity, we pool the fluorescence counts from multiple trapping sites and experimental runs for each species. The resulting count histograms are shown in Figs. \ref{B}(a) and \ref{B}(b). Each histogram is fitted to a double-Gaussian function,
\begin{equation}
    H(C)=\sum_{i=0}^{1} A_i
    \exp\left[-\frac{(C-\mu_i)^2}{2\sigma_i^2}\right],
\end{equation}
where $C$ denotes the integrated fluorescence count, and the subscripts $i=0$ and $1$ correspond to empty and singly occupied sites, respectively.

We normalize the two fitted Gaussian components individually to obtain the conditional probability densities $G_0(C)$ and $G_1(C)$. For a discrimination threshold $C_{\rm th}$, the
false-positive and false-negative probabilities are given by
\begin{align}
    \epsilon_0 &=
    \int_{C_{\rm th}}^{+\infty} G_0(C)\,dC,\\
    \epsilon_1 &=
    \int_{-\infty}^{C_{\rm th}} G_1(C)\,dC.
\end{align}

The discrimination fidelity is defined as
\begin{equation}
    \mathcal{F}_{\rm det}
    =1-\frac{\epsilon_0+\epsilon_1}{2}.
\end{equation}

The optimal discrimination threshold is determined by
maximizing $\mathcal{F}_{\mathrm{det}}$ and corresponds
to the intersection of the two normalized Gaussian
distributions between their respective means.
Statistical uncertainties are estimated using a
nonparametric bootstrap procedure. For each species,
we generate $5000$ bootstrap samples by resampling the
measured fluorescence counts with replacement.
For each bootstrap sample, we repeat the double-Gaussian
fit and threshold optimization. The standard deviation
of the resulting fidelity distribution is taken as the
statistical uncertainty.
We obtain single-atom discrimination fidelities of $99.995(2)\%$ for Rb and $99.936(16)\%$ for Yb.

\subsection{Imaging survival probability}

To characterize atom loss during simultaneous fluorescence
imaging, we acquire two consecutive images of both species
under identical imaging conditions. For each species, we
identify the trapping sites occupied in the first image
and determine the fraction of these sites that remain
occupied in the second image. The conditional survival
probability is defined as
\begin{equation}
P_{\mathrm{surv}}=
\frac{N_{11}}{N_{10}+N_{11}},
\end{equation}
where $N_{11}$ denotes the number of sites occupied in
both images and $N_{10}$ denotes the number of sites
occupied in the first image but empty in the second.
We obtain imaging survival probabilities of
$95.7(27)\%$ for Rb and $91.6(25)\%$ for Yb under
simultaneous imaging conditions.

During simultaneous imaging, the $399~\mathrm{nm}$
light used to excite Yb fluorescence can photoionize
Rb atoms in the $5P_{3/2}$ excited state.
Within a two-level approximation, we estimate the
excited-state population of Rb as
\begin{equation}
f_e=\frac{1}{2}
\frac{s}{1+s+4(\Delta/\Gamma)^2},
\end{equation}
where $s=I_{\mathrm{cool}}/I_{\mathrm{sat}}$ is the
total on-resonance saturation parameter of the four
cooling beams, $\Delta$ is the effective detuning,
and $\Gamma$ is the natural linewidth.
Using $s=76.3$ and $\Delta/2\pi=-78.8~\mathrm{MHz}$, we obtain
$f_e\simeq0.051$.

The photoionization probability during an exposure
of duration $t$ is estimated as
\begin{equation}
P_{\mathrm{PI}}=1-\exp\left(
-f_e\sigma_{\mathrm{PI}}
\frac{I_{399}\lambda_{399}}{hc}t
\right),
\end{equation}
where $\sigma_{\mathrm{PI}}$ is the photoionization
cross section and $I_{399}$ is the peak intensity
of the Yb imaging beam.
We approximate the photoionization cross section at
$399~\mathrm{nm}$ by the measured value of
$1.18(10)\times10^{-17}~\mathrm{cm^2}$ at
$401.5~\mathrm{nm}$~\cite{witkowski2018photoionization}.
For $I_{399}=0.48~\mathrm{mW/cm^2}$ and
$t=50~\mathrm{ms}$, we obtain
$P_{\mathrm{PI}}\simeq0.003\%$, which is negligible
compared with the measured Rb imaging loss.

\section{Spatial registration of the dual-species tweezer arrays}
\label{app.C}

The Rb and Yb fluorescence signals are imaged onto separate regions of the same qCMOS camera to reduce overlap between signals and backgrounds of the two imaging channels. To determine the relative atomic positions in the transverse $xy$ plane, we establish a coordinate mapping between the two channels.
A single $852$ nm tweezer serves as a common spatial reference. We sequentially position the tweezer at nine reference locations across the array region. At each location, Rb and Yb atoms are loaded and imaged separately without changing the tweezer position. 

The centers of the Rb and Yb fluorescence spots recorded on the same qCMOS camera provide paired imaging coordinates corresponding to the same transverse trapping position.
We fit an affine transformation to these coordinate pairs to account for relative translation, rotation, scaling and shear between the two imaging channels. This transformation allows the measured Rb and Yb positions to be compared in a common transverse coordinate system. The fit yields a two-dimensional root-mean-square residual of $0.24~\mu$m across the nine calibration positions.

\begin{figure}[t]
    \centering
     \includegraphics[width=1\linewidth]{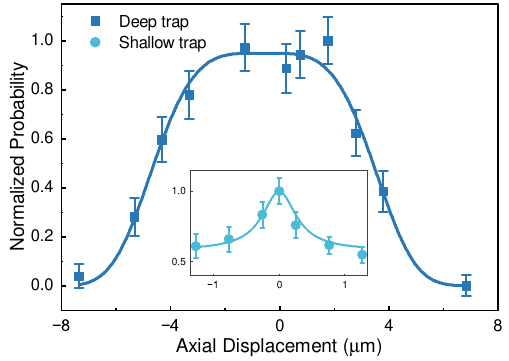}
     \caption{ Calibration of the relative axial alignment of the $532$ nm and $852$ nm tweezers. Normalized round-trip transfer probability of individual Yb atoms as a function of the relative axial displacement $\Delta z$ between the two tweezers. The main panel and inset correspond to Yb trap depths of approximately 2.0 and 1.0~mK in the 852~nm tweezer, respectively.  The transfer probabilities for the two trap depths are independently normalized to their respective maximum values.
 }
    \label{C}
\end{figure}

We calibrate the relative axial alignment of the $532$ nm and $852$ nm tweezers using round-trip transfer of a single Yb atom.
After transverse alignment, a Yb atom initially trapped in the $532$ nm tweezer is transferred to the $852$ nm tweezer and subsequently transferred back. We repeat this sequence at different relative axial positions and measure the probability of detecting the atom in the $532$ nm tweezer after the round trip. 
Fig.~\ref{C} shows the normalized round-trip transfer probabilities for two different depths of the 852~nm tweezer, corresponding to Yb trap depths of approximately 2.0 and 1.0~mK. The shallow trap exhibits a narrower transfer profile, providing greater sensitivity to the relative axial displacement.
We define $\Delta z=0$ as the position of maximum round-trip transfer probability measured with the shallow 852~nm tweezer. 
After correcting for imaging losses, the peak round-trip transfer probability reaches $91.7\%$.

To calibrate the axial displacement, we vary the Fresnel lens phase added to the hologram displayed on the SLM and measure the corresponding axial shift of the intermediate focus formed by the first relay lens. The measured focal shifts agree with the calculated values to within $5.5\%$.
The corresponding axial displacement in the atomic plane is obtained by accounting for the longitudinal magnification of the subsequent imaging optics. Together, these calibrations establish the relationship between the applied Fresnel lens phase and the interplane separation $\Delta z$.

\section{Loss dynamics of Rb--Yb atom pairs}
\label{app.D}

For each species $s\in\{\mathrm{Rb},\mathrm{Yb}\}$, we model the single-atom recovery probability in Fig.~\ref{fig5}(c) as
\begin{equation}
S_s^{\mathrm{single}}(t)=A_s e^{-\gamma_s^{\mathrm{single}}t},
\label{D1}
\end{equation}
where $A_s\in[0,1]$ is the effective initial recovery
probability and $\gamma_s^{\mathrm{single}}$ is the reference
loss rate.
For independent losses, the expected pair lifetime is
\begin{equation}
\tau_{\mathrm{ind}}=
\frac{1}{\gamma_{\mathrm{Rb}}^{\mathrm{single}}
+\gamma_{\mathrm{Yb}}^{\mathrm{single}}}.
\end{equation}

In Fig.~\ref{fig5}(d), $P_{11}$, $P_{10}$, $P_{01}$, and $P_{00}$ denote the probabilities of recovering both atoms, only Rb, only Yb, and neither atom, respectively. 
From the pair state, $\gamma_s^{\mathrm{pair}}$ is the rate of losing only the atom of species $s$, and $\gamma_2$ is the rate of losing both atoms in a single event.
In the reference model (A), we assume that an atom alone in the common tweezer is lost at the corresponding
single-atom reference rate $\gamma_s^{\mathrm{single}}$.
The rate equations are then given by
\begin{equation}
\begin{aligned}
\dot P_{11}&=-(\gamma_{\mathrm{Rb}}^{\mathrm{pair}}
+\gamma_{\mathrm{Yb}}^{\mathrm{pair}}+\gamma_2)P_{11},\\
\dot P_{10}&=\gamma_{\mathrm{Yb}}^{\mathrm{pair}}P_{11}
-\gamma_{\mathrm{Rb}}^{\mathrm{single}}P_{10},\\
\dot P_{01}&=\gamma_{\mathrm{Rb}}^{\mathrm{pair}}P_{11}
-\gamma_{\mathrm{Yb}}^{\mathrm{single}}P_{01},\\
\dot P_{00}&=\gamma_2 P_{11}
+\gamma_{\mathrm{Rb}}^{\mathrm{single}}P_{10}
+\gamma_{\mathrm{Yb}}^{\mathrm{single}}P_{01}.
\end{aligned}
\label{eq:pair_rate}
\end{equation}
The effective lifetime of the pair state is
\begin{equation}
\tau_{\mathrm{pair}}=
\frac{1}{\gamma_{\mathrm{Rb}}^{\mathrm{pair}}
+\gamma_{\mathrm{Yb}}^{\mathrm{pair}}+\gamma_2}.
\end{equation}

All rates are nonnegative. To allow for incomplete pair recovery at zero hold time, we fit $P_{ij}(0)\geq 0$ subject to $\sum_{ij}P_{ij}(0)=1$. We do not separately model misclassification during return
transport or imaging.

To assess how the assumed loss rate of the remaining atom affects the inferred pair loss rates, we consider two alternatives to model A.
In model B, atoms initially alone retain the single-atom reference rate, whereas those left alone by the loss of their partner during the hold decay at a separately fitted rate $\kappa_s$ for each species.
In model C, both populations decay at $\kappa_s$, independently of the single-atom reference rate.

For each model, we jointly fit the single-atom and pair recovery data using Gaussian and multinomial likelihoods, respectively.
Parameter uncertainties are determined using the profile-likelihood method.
Uncertainties in parentheses denote half the width of the nominal $68.3\%$ confidence interval, defined by an increase of $0.5$ in the negative log-likelihood relative to its minimum.

Across the three models, the fitted pair lifetime varies by less than $2~\mathrm{ms}$, and the best-fit loss-rate shifts remain negative for Rb and positive for Yb (Table~\ref{tab:loss-models}).
The uncertainties in both shifts increase when the loss rates of the remaining atoms are allowed to vary independently of the single-atom reference rates.

\begin{table}[t]
\caption{\label{tab:loss-models}
Comparison of the fitted pair lifetime and species-resolved
loss-rate shifts under the three models.
The loss-rate shifts are given in $\mathrm{s}^{-1}$.}
\begin{ruledtabular}
\begin{tabular}{lccc}
Model & A & B & C \\
\hline
$\tau_{\mathrm{pair}}$ (s)
& $1.37(15)$ & $1.37(15)$ & $1.37(15)$ \\
$\Delta\gamma_{\mathrm{Rb}}$
& $-0.150(54)$ & $-0.170(79)$ & $-0.193(113)$ \\
$\Delta\gamma_{\mathrm{Yb}}$
& $+0.274(92)$ & $+0.319(110)$ & $+0.343(139)$ \\
\end{tabular}
\end{ruledtabular}
\end{table}

\section{Dual-species atom rearrangement}
\label{app.F}

\subsection{Experimental protocol}

Each experimental cycle consists of three stages: initial
fluorescence imaging (Pre), simultaneous dual-species
rearrangement, and final fluorescence imaging (Post).
The Pre images reveal the initial positions of Rb and Yb
atoms in their respective tweezer arrays.
For each species, we employ a Tetris-based heuristic
algorithm~\cite{Wang2023Tetris} in which each target column is
first allocated at least the required number of atoms
through horizontal transfers.
The atoms are then sorted vertically into their target sites.
If the algorithm fails, a vacancy-based strategy is employed
to determine alternative transport paths and fill the
target vacancies.

The resulting transport sequences are converted into
radio-frequency (RF) chirps.
A four-channel arbitrary waveform generator (AWG, Spectrum Instrumentation, M4i.6622-x8) drives the two independent 2D AOD systems in parallel.

\subsection{Numerical simulation of large-scale rearrangement}

To quantify the time advantage of parallel dual-species
rearrangement, we perform numerical simulations of two
interleaved $L\times L$ optical tweezer arrays, with
$L\in\{4,6,8,10,12,16,20\}$.
For each species, $L^2/2$ atoms are randomly distributed
among the static traps.
The two species are then rearranged into a central
checkerboard array containing a total of $N=L^2$ atoms.

We generate 100 random initial configurations for each
of $L=4,6,8$ and 1000 for each of $L=10,12,16,20$.
Only configurations for which transport sequences are
successfully planned for both species are included
in the timing comparison.
The planning success rates are $100\%$ for $L\leq12$,
$80.2\%$ for $L=16$, and $21.9\%$ for $L=20$.

For each successfully planned configuration, we use
the same transport sequences to compare serial and
parallel rearrangement times. We denote the individual
rearrangement times of Rb and Yb by $T_{\mathrm{Rb}}$
and $T_{\mathrm{Yb}}$, respectively.

Neglecting synchronization overhead, the total rearrangement times are $T_{\mathrm{serial}}=T_{\mathrm{Rb}}+T_{\mathrm{Yb}}$
and
$T_{\mathrm{parallel}}=\max(T_{\mathrm{Rb}},T_{\mathrm{Yb}})$.
Parallel execution therefore saves the time required to complete the shorter sequence.

We define the relative reduction in mean rearrangement
time as
\begin{equation}
\eta
= 1-\frac{\langle T_{\mathrm{parallel}}\rangle}
         {\langle T_{\mathrm{serial}}\rangle}
= \frac{1}{2}
  -\frac{\langle |T_{\mathrm{Rb}}-T_{\mathrm{Yb}}| \rangle}
        {2\langle T_{\mathrm{serial}}\rangle},
\end{equation}
where we average over successfully planned configurations
at fixed $N$.
The maximum reduction of $50\%$ is achieved when
$T_{\mathrm{Rb}}=T_{\mathrm{Yb}}$ for each configuration.

In this model, $\eta$ increases from $41.5\%$ at $N=16$
to $47.7\%$ at $N=400$. At $N=400$, the mean time
decreases from $1.87~\mathrm{s}$ to $0.98~\mathrm{s}$.

\bibliography{apssamp}% Produces the bibliography via BibTeX; jnrlst is a style warning.

\end{document}